\documentclass[letterpaper,twocolumn,10pt]{article}
\usepackage{usenix2019_v3}
\usepackage{amsmath}
\usepackage{graphicx}
\usepackage[caption=false]{subfig}
\usepackage{booktabs}
\usepackage{array}
\usepackage{enumitem}
\graphicspath{{figures/}}
\hypersetup{hidelinks}
\newcommand{\sysname}{ShadowTool}
\newcommand{\subject}[1]{\par\noindent\textbf{#1}\enspace\ignorespaces}
\newcommand{\insight}[2]{\par\smallskip\noindent\begingroup\setlength{\fboxsep}{4pt}\setlength{\fboxrule}{0.4pt}\fbox{\parbox{\dimexpr\linewidth-2\fboxsep-2\fboxrule\relax}{\textbf{Insight #1:} \textit{#2}}}\par\endgroup\smallskip}
\AtBeginDocument{\typeout{OSDI-LAYOUT textwidth=\the\textwidth;
textheight=\the\textheight; columnsep=\the\columnsep;
baselineskip=\the\baselineskip}}

\hypersetup{pdftitle={ShadowTool: Advancing Serverless Workflows Ahead of Agent Decisions},pdfauthor={Shaoxuan Zhou, Wanqing Long, Hancheng Lu, Baolin Chong, Yuhan Wang, Fengqian Guo}}
\begin{document}
\date{}
\title{\Large\bf \sysname: Advancing Serverless Workflows Ahead of Agent Decisions}
\author{%
{\rm Shaoxuan Zhou\textsuperscript{1}\thanks{These authors contributed equally and share first authorship.}, Wanqing Long\textsuperscript{1}\footnotemark[1], Hancheng Lu\textsuperscript{1}}\\
{\rm Baolin Chong\textsuperscript{2}, Yuhan Wang\textsuperscript{1}, Fengqian Guo\textsuperscript{1}\thanks{Corresponding author.}}\\
\textsuperscript{1}USTC \qquad \textsuperscript{2}NAUU
}
\maketitle
\begin{abstract}
LLM agents use tools to execute computational workflows, with serverless platforms offering on-demand execution. Repeated model decisions between tool calls introduce delays and repeated context processing. Speculative execution can hide tool latency, but returning results only after matching agent requests preserves these decisions and their token costs. We present \sysname{}, a runtime that turns advance tool computation into fewer model decisions and lower token cost. By predicting tool dependencies from serverless runtime observations, \sysname{} advances multiple computation steps without intervening model decisions and delivers the completed results together before the next model request. This gives the agent results ahead of its anticipated calls, substantially reducing interaction rounds and token consumption. We evaluate \sysname{} against SOTA systems and controlled baselines on ShadowBench, our 524-task suite. \sysname{} reduces mean task time and token consumption by 47.1\% and 72.9\% over serial ReAct, and by 28.0\% and 35.9\% over Batch ReAct. Under Poisson arrivals simulating production resource contention, it reduces mean end-to-end latency by up to 56.9\% over PASTE-like speculative execution.

\end{abstract}
\section{Introduction}
\label{sec:introduction}

LLM agents increasingly perform computational tasks by invoking external tools, from training models to aggregating data and analyzing video~\cite{yao2023react,wu2023autogen}. Serverless platforms support these tools through on-demand execution and elastic resource management~\cite{shahrad2020serverless}, as illustrated by Amazon Bedrock's Lambda-backed agents and FaaS-based agent orchestration~\cite{aws2026bedrocklambda,kollorath2026fame}. Efficient execution requires coordinating model decisions with the computation they initiate~\cite{chaudhry2026murakkab,lin2024parrot}. In particular, workflow cost depends not only on how quickly tools run, but also on how many model interactions are needed to complete their work.

The usual request--response interaction couples computation progress to agent decisions. In serial ReAct, the model requests an operation, receives its observation, and decides what to request next~\cite{yao2023react}. Yet the order of these decisions need not reflect the computation's dependencies: independent operations may have their inputs available already, and dependent operations may become executable as predecessors produce artifacts. Waiting for explicit requests delays this work. Each additional decision also processes the task, tool descriptions, and accumulated observations again. Even when a tool result has been computed speculatively, withholding it until a matching request arrives leaves the agent generating a call for finished work. Requiring explicit agent calls to obtain tool results therefore delays useful computation before it starts and incurs unnecessary model decisions after it finishes. With concurrent tasks, these requests also occupy shared model endpoints and can increase admission and model-request waiting.

Existing approaches address this interaction from two directions. Agent-side methods group independent calls within a decision or plan future calls and dependencies~\cite{kim2024llmcompiler,xu2023rewoo}. Batching exposes the parallelism the model declares, while planning can advance execution across multiple steps. However, later arguments and choices can depend on intermediate observations, so the complete workflow cannot always be determined upfront. Runtime-side methods reduce startup, invocation, and communication overheads through prewarming, workflow transformations, and efficient data passing~\cite{daw2020xanadu,mahgoub2022orion,mahgoub2022wisefuse,mahgoub2021sonic,zhang2025quilt}. Speculative execution starts functions before their ordinary invocation point~\cite{stojkovic2023specfaas}; PASTE overlaps speculative tool execution with model generation and releases results when the agent issues matching calls~\cite{sui2026paste}. Such reuse hides tool waiting but preserves the decisions that request those results. The remaining opportunity is to use the evolving computation graph to advance both tool execution and the agent's next decision.

We present \sysname{}, a runtime that advances tool computation and proactively delivers results across agent decision boundaries. Our central observation is that tool dependencies visible to the serverless runtime can advance computation beyond the agent's current requests, while delivering the resulting outputs before the next decision lets the agent skip calls for work already completed. \sysname{} predicts these dependencies from execution history and runtime observations, advances the resulting computation, and delivers completed results together before the next model request. The agent can then continue with subsequent work or submission instead of requesting each completed operation. The agent continues to make choices informed by intermediate observations.

Realizing this mechanism requires coordinating prediction, execution, and model dispatch. Future calls must be inferred as the workflow unfolds; predicted inputs must resolve to concrete artifacts; and completed results must reach the agent before it generates requests for the same work. Three components address these requirements. \textbf{ShadowCast} predicts a bounded continuation graph from the current execution prefix. \textbf{ShadowForge} binds its inputs, checks execution eligibility, and advances ready operations under a concurrency budget as predecessors complete. \textbf{ShadowBridge} waits for the accepted graph's executable work to settle, then publishes completed results with their operation identities and artifact references before dispatching the next model request. Together, they let one decision build on the results of multiple tool operations.

We implement \sysname{} using an Inspect AI-based harness~\cite{inspectai} and serverless tools, and construct \textbf{ShadowBench}: 524 tasks spanning Stacking, MapReduce, and Video, built on and extending vSwarm's serverless tools~\cite{vswarm}. Our evaluation compares six methods, studies prediction and execution budgets, and uses Poisson arrivals to simulate contention for shared model and tool resources in production. Across the three scenarios, \sysname{} reduces mean task time by 47.11\% and tokens by 72.89\% relative to Serial ReAct, and by 27.99\% and 35.87\% relative to Batch ReAct. Against PASTE-like, which adapts PASTE's speculative execution to our graph predictor and serverless tools while retaining request-time reuse, it reduces reasoning rounds by 75.15\% and tokens by 73.16\% with largely unchanged mean completion time. Under all four arrival rates, \sysname{} achieves lower mean end-to-end latency than Batch ReAct and PASTE-like; at the highest load, the reductions are 28.80\% and 56.88\%, respectively. These gains preserve observed task success rates, with single-task sampled tool CPU use close to both methods.

\subject{Summary.} This paper makes the following contributions:
\begin{itemize}[nosep,itemsep=1pt,leftmargin=0pt,itemindent=\parindent,labelsep=0.5em,listparindent=\parindent]
\item \sysname{}, a runtime that exploits serverless tool dependencies to predict, execute, and deliver future work ahead of agent requests, reducing model interactions and token cost.
\item ShadowBench, a reproducible suite of 524 tasks spanning Stacking, MapReduce, and Video, with artifact dependencies and executable graders for evaluating agent-driven serverless workflows.
\item An evaluation demonstrating substantial reductions in task completion time, LLM reasoning rounds, and token consumption, alongside lower latency under concurrent arrivals, without reducing observed task success rates.
\end{itemize}

\section{Background and Motivation}
\label{sec:background}

Agent-driven serverless workflows combine model decisions with tool execution (Section~\ref{sec:background-foundations}). This interaction creates optimization opportunities that existing approaches only partially address (Section~\ref{sec:background-gaps}). A taxi-analysis example makes these opportunities concrete, illustrating how tool dependencies and proactive result delivery can advance computation with fewer agent decisions (Section~\ref{sec:background-example}).

\subsection{Agent-driven Serverless Workflows}
\label{sec:background-foundations}
\label{sec:background-workflows}

An LLM agent uses external tools to achieve a user goal. At each decision the model receives the task, tool descriptions, and accumulated observations, then selects an operation and its arguments. Tools execute requests and return observations for subsequent decisions. ToolLLM and Gorilla develop models that select APIs and generate calls from instructions and interface descriptions~\cite{qin2024toolllm,patil2024gorilla}. ReAct organizes this interaction by interleaving reasoning, actions, and observations~\cite{yao2023react}. In serial ReAct, the agent invokes one tool, waits for its observation, and requests another model decision. The loop ends when the agent submits its result.

Serverless computing lets developers deploy functions or services while the platform manages instance creation, request routing, resource allocation, and scaling. These functions can implement agent tools for tasks such as model training, data aggregation, and video analysis. Tools store outputs as artifacts and return observations and references, allowing agents to reason about the results and tools to consume them.

As agents take on computational tasks, their tool types, invocation rates, and resource needs vary across execution stages. Serverless platforms accommodate these demands through independent deployment and elastic resource allocation. The agent composes tool operations according to its goal and intermediate observations, while the platform supplies execution capacity on demand. Amazon Bedrock's Lambda-backed agent tools and FAME's FaaS-based agent orchestration illustrate this integration~\cite{aws2026bedrocklambda,kollorath2026fame}.

\begin{figure*}
\centering
\subfloat[Serial ReAct execution.\label{fig:a2-serial}]{%
\begin{minipage}[c][0.204\textwidth][c]{0.48\textwidth}
\centering
\includegraphics[width=0.95\linewidth]{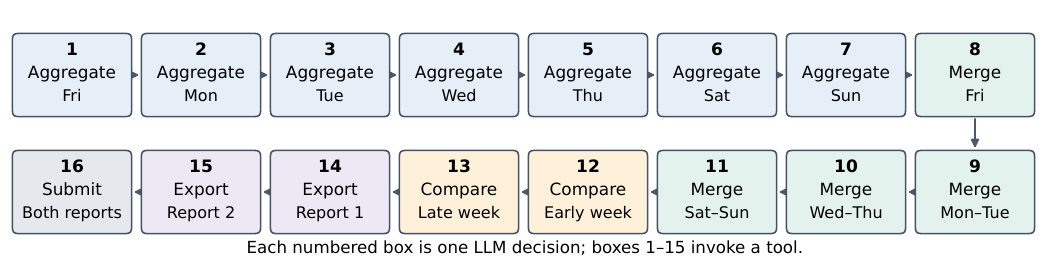}
\end{minipage}}
\hfill
\subfloat[Computation graph.\label{fig:a2-dependencies}]{%
\begin{minipage}[c][0.204\textwidth][c]{0.48\textwidth}
\centering
\includegraphics[width=0.95\linewidth]{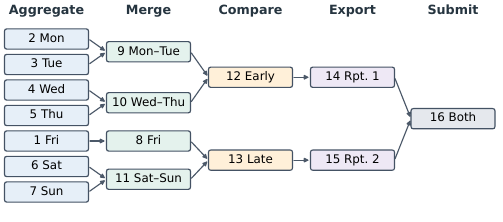}
\end{minipage}}
\caption{Taxi analysis as (a) a serial ReAct sequence and (b) its underlying dependency graph. Node identifiers match across views; arrows denote decision order in (a) and data dependencies in (b).}
\label{fig:a2-example}
\end{figure*}

\subsection{Execution Model and Optimization Gaps}
\label{sec:background-gaps}

Task completion time spans model decisions and serverless tool execution, motivating optimization of both. Agent-side methods group independent tool calls or plan their dependencies to expose parallelism and reduce repeated decisions. Runtime-side methods reduce tool execution overheads and overlap computation with model generation.

\subject{Agent-side optimization.} Batched tool calling groups independent operations into one model response, allowing them to execute concurrently and share a reasoning round. Its parallelism is determined by the operations that the agent includes in that batch. Subsequent operations wait for another decision to declare them, even when their inputs become ready as the current batch executes. CodeAct instead expresses actions as executable code, allowing an agent to compose tool operations and revise its actions using execution feedback~\cite{wang2024codeact}. LLMCompiler exposes parallelism through a dependency graph and executes calls as their inputs become ready~\cite{kim2024llmcompiler}. Its initial plan lacks intermediate observations, so choices that depend on execution results may require revision. Feedback-driven replanning updates the graph, introducing additional model requests and context processing.

\subject{Runtime-side optimization.} Prompt Cache, SGLang, and ContextPilot reuse attention state across shared prompt modules, prefixes, or contexts to accelerate model requests~\cite{gim2024promptcache,zheng2024sglang,jiang2026contextpilot}. For serverless tools, prewarming reduces startup delays, caching avoids repeated computation, and function fusion reduces invocation and communication costs; Quilt merges functions to shorten chains of cold starts~\cite{zhang2025quilt}. Beyond accelerating individual operations, PASTE predicts future tool calls and executes them speculatively during model generation, releasing their results when the model issues matching calls~\cite{sui2026paste}. These techniques reduce execution costs and exposed tool waiting, but leave the agent responsible for requesting subsequent operations. Even when a result is already available, the agent must still generate the corresponding call, retaining the decision rounds and their token cost.

These approaches lead us to consider, how runtime acceleration could further support agent decisions? Given that agent-driven workflows progressively expose tool arguments, dependencies, and execution results, could the runtime use this information to anticipate upcoming computation and let the agent advance several steps in a single decision? As inputs become available, the runtime could execute predicted operations and deliver their completed results before the next model request. The agent could then continue from the work already performed, reducing tool waiting, intermediate reasoning rounds, and repeated context processing. The following example illustrates this opportunity.

\subsection{Advance Execution, Fewer Decisions}
\label{sec:background-example}
\label{sec:background-insight}

Consider a data analysis task: analyze one week of taxi revenue by pickup zone and deliver two comparison reports. The first compares Monday--Tuesday with Wednesday--Thursday; the second compares Friday with the weekend. The task provides seven daily data partitions and specifies the aggregation of total trip charges by pickup zone. Each report must include the comparison and its supporting aggregate datasets.

A straightforward serial ReAct execution takes 16 LLM rounds: seven daily aggregations, four range merges, two comparisons, two report exports, and a final submission (Figure~\ref{fig:a2-example}(a)). Each tool call follows a separate model decision, with its observation returned before the next decision. Yet this serial sequence obscures an underlying dependency graph in which many operations can proceed independently (Figure~\ref{fig:a2-example}(b)). All seven daily aggregations have their inputs available from the start, and each range merge requires only its constituent daily results. For example, the Friday merge (step 8) can follow the Friday aggregate (step 1) immediately, without waiting for steps 2--7. Each comparison then joins its required range results, and the two report branches can proceed independently through export. Recovering these dependencies exposes both parallel operations and successors that can start as soon as their inputs become ready.

Measurements of this task confirm the opportunity. Across three repetitions, request-time speculative reuse reduces mean completion time from 38.64 to 25.56\,s but preserves all 16 model decisions and 136,545 tokens per execution. Batch ReAct requires five decisions and 46,916 tokens, while \sysname{} completes the task in \textbf{three} decisions and averages \textbf{28,049} tokens. After the initial aggregation request, the runtime advances the predicted aggregation, merge, and comparison dependencies and delivers their results before the second decision. The agent then requests export and, after both reports become available, submits them in the third decision. These measurements show that accelerating tools alone leaves interaction costs intact, whereas advancing computation and proactively delivering results can eliminate intermediate requests. Section~\ref{sec:eval-delivery} examines the execution traces.

This opportunity motivates \sysname{}: using invocation history, artifact references, and execution state available at the serverless runtime to advance computation and deliver results before the agent requests them. Section~\ref{sec:design} presents its design.

\section{\sysname{} Design}
\label{sec:design}

\begin{figure}
\centering
\includegraphics[width=0.69\linewidth]{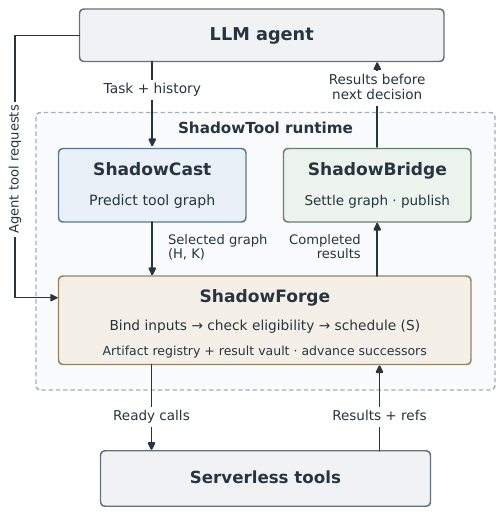}
\caption{\sysname{} architecture.}
\label{fig:shadowtool-overview}
\end{figure}

\sysname{} places a predictive execution runtime between the agent and its serverless tools. Figure~\ref{fig:shadowtool-overview} shows its three components. \textbf{ShadowCast} predicts a graph of upcoming operations from the current task and execution prefix. \textbf{ShadowForge} binds these operations to concrete inputs, executes ready work, and advances dependent operations as results become available. \textbf{ShadowBridge} brings completed results into the agent's context before its next decision. We implement \sysname{} on Inspect AI's open-source ReAct harness~\cite{inspectai}. We first introduce ShadowBench, our task suite for training and evaluation, then describe the three components.

\subsection{ShadowBench}
\label{sec:design-task-suite}

Existing agent benchmarks evaluate interactive environments and web tasks, as in AgentBench and WebArena~\cite{liu2024agentbench,zhou2024webarena}, or tool use and user interaction, as in GTA and $\tau$-bench~\cite{wang2024gta,yao2025taubench}. They do not target computational workflows where agents invoke serverless tools and pass intermediate artifacts between dependent operations. For this setting, we construct ShadowBench, 524 tasks spanning tabular ensemble modeling, MapReduce analytics, and video analysis. Each task specifies a user goal, available inputs and configurations, public constraints, and required deliverables. The agent selects tool calls based on these requirements and observations, while serverless tools execute operations and exchange outputs through artifact references. Executable graders check final deliverables, enabling joint evaluation of task success, completion time, token consumption, and runtime resource use.

\subject{Serverless foundation.} ShadowBench adapts vSwarm's Stacking Training, Map-Reduce, and Video Analytics benchmarks into individually callable agent tools~\cite{vswarm}. We retain Stacking's base-model training, prediction collection, and meta-model training, adding data preparation, robustness evaluation, explanations, and packaging. We adapt MapReduce aggregation to taxi partitions and business ranges, adding coverage checks, comparisons, and export. We adapt Video decoding and SqueezeNet classification for CPU execution, adding summaries, comparisons, and evidence packaging. All three scenarios add typed artifact references, task-scoped state, public configuration catalogs, and grading contracts.

\subject{Task construction.} We construct tasks from real datasets and executable analysis pipelines. We package computational operations as containerized tools deployed through Knative, with explicit argument schemas, output types, and artifact references. We define tasks combining these operations into a concrete deliverable, such as a model package, comparison report, or video evidence package. Task definitions were generated using GPT-5.6-sol and reviewed by humans. Reference executions and automated checks validate task contracts, including required outputs, input coverage, and grading rules.

\subject{Three computational scenarios.} \textit{Stacking} tasks build and deliver ensemble models from tabular datasets, potentially under multiple preparation or modeling profiles. Dependencies connect candidate predictions to ensembles and model artifacts to evaluation and packaging. \textit{MapReduce} tasks analyze NYC TLC taxi records over specified business ranges and deliver comparison reports with supporting aggregates. Overlapping ranges share upstream computation, while separate comparisons advance as their inputs become ready. The example in Section~\ref{sec:background-example} belongs to this scenario. \textit{Video} tasks analyze video collections and deliver reports with supporting evidence. Tasks specify analysis requirements, selection rules, and evidence coverage; frame and classification provenance links reports to the material needed for subsequent comparisons and packaging.

\subject{Workflow structures.} Table~\ref{tab:shadowbench-families} lists the 12 task families and their sizes. Across the three scenarios, these families cover independent branches, shared intermediate results, branch-local progress, and result-dependent selection, connecting runtime graph structures to concrete task goals.

\begin{table}
\centering
\footnotesize
\setlength{\tabcolsep}{3pt}
\renewcommand{\arraystretch}{1.0}
\begin{tabular*}{\linewidth}{@{\extracolsep{\fill}}>{\raggedright\arraybackslash}p{0.36\linewidth}r>{\raggedright\arraybackslash}p{\dimexpr0.64\linewidth-40pt\relax}@{}}
\toprule
Task family & Tasks & Key feature \\
\midrule
\multicolumn{3}{@{}l}{\textbf{Stacking}} \\
Independent modeling & 74 & Independent modeling profiles \\
Shared model inputs & 74 & Shared candidates or predictions \\
Local model progress & 73 & Per-profile evaluation, explanation, and packaging \\
Diagnostic selection & 75 & Diagnostic-driven configuration selection \\
\midrule
\multicolumn{3}{@{}l}{\textbf{MapReduce}} \\
Basic aggregation & 27 & Aggregation and export over specified ranges \\
Overlapping ranges & 27 & Shared partition aggregates across ranges \\
Local report progress & 27 & Independent progress of two comparison reports \\
Aggregate-based selection & 27 & Result-driven comparison selection \\
\midrule
\multicolumn{3}{@{}l}{\textbf{Video}} \\
Basic video analysis & 30 & Multi-clip analysis with reports and evidence \\
Shared frame analysis & 30 & Shared classified frames across reports \\
Local video progress & 30 & Per-clip summarization and delivery \\
Evidence selection & 30 & Label-driven clip and evidence selection \\
\midrule
\textbf{All families} & \textbf{524} & \\
\bottomrule
\end{tabular*}
\caption{ShadowBench task families and unique task counts.}
\label{tab:shadowbench-families}
\end{table}

\subject{Grading, splits, and release.} Each task includes an executable grader that checks submitted artifacts against task requirements. Checks cover model quality and required model reports, aggregation correctness and range coverage, or video selection and evidence provenance. We partition the tasks into 344 training, 52 validation, and 128 test tasks using dataset identities, taxi date windows, and video source and derivation relationships. The test set comprises 48 Stacking, 32 MapReduce, and 48 Video tasks. We freeze task definitions, prompts, tool schemas, configuration catalogs, graders, and source manifests together. We plan to release ShadowBench with tool implementations, data preparation scripts, split manifests, deployment configurations, and execution and grading entry points. New tasks can reuse these tools by supplying inputs, public requirements, and a grading contract.

\subsection{ShadowCast}
\label{sec:design-shadowcast}

ShadowCast predicts a continuation graph at an agent decision boundary. Its input includes public task requirements, tool configurations, the observed execution prefix, and available artifact metadata. Its output is a directed acyclic graph whose nodes represent prospective tool operations. Each node contains a tool identity, configuration parameters, and symbolic input references. A reference can identify an initial input, an existing prefix result, or the output of another predicted node. Predicted-output references define dependency edges.

\subject{Learning from execution prefixes.} We collect serial ReAct executions on ShadowBench's training tasks and reconstruct dependencies from tool arguments and artifacts. Each decision prefix becomes an input example, and subsequent operations supervise tool selection, configuration selection, and input references. Artifact identities use symbolic representations, allowing the model to learn relationships such as ``consume the output of this producer'' across task instances. Collection-valued inputs preserve their members so merges and ensemble construction can express multiple predecessors. Training examples are weighted to give each source isolation unit equal total weight, distributed across its prefixes.

\subject{Predictor architecture.} We train a separate compact predictor for each scenario. A two-layer Transformer encoder~\cite{vaswani2017attention} with four attention heads and a hidden dimension of 64 encodes the event history. We combine its representation with task features and a pooled representation of the available artifact memory. A recurrent decoder emits nodes through three learned decisions: a tool or end-of-graph symbol, a configuration or parameter template, and pointers to required inputs. Each emitted node's symbolic output becomes available to later decoder steps. Type masks restrict pointer choices to compatible artifact kinds, and configuration masks select from the applicable catalog. Parameter templates can copy values from public task requirements. These pointers determine dependencies, while the runtime resolves their concrete artifact references. We train for 20 epochs using AdamW, teacher forcing, and tool, configuration, and pointer prediction losses.

\subject{Selecting the continuation graph.} ShadowCast predicts from a fixed snapshot of the current public execution prefix and selects a continuation graph under a dependency horizon $H$ and a node budget $K$. $H$ bounds dependency depth and $K$ bounds the selected node count (Table~\ref{tab:shadowforge-controls}). Selection preserves predicted order and retains required ancestors within the same budget; for example, a comparison retains its required aggregation and merge predecessors. ShadowCast passes this graph and symbolic inputs to ShadowForge for binding and execution. The event encoder uses a bounded history window, while the runtime retains artifact identities and available results for binding and reuse. New calls and observations update the prefix for prediction at later decision boundaries. Section~\ref{sec:eval-prediction} evaluates prediction quality and cost, and result delivery.

\subsection{ShadowForge}
\label{sec:design-shadowforge}

ShadowForge turns a selected graph into serverless invocations. It maintains a task-scoped artifact registry, operation records, and a result vault that associates each execution with its inputs, configuration, state, and output. Binding and scheduling respond to both agent requests and tool completions, allowing the runtime to advance through several dependency levels between model decisions.

\subject{Graph scope and execution capacity.} Three controls determine how much work the runtime can advance (Table~\ref{tab:shadowforge-controls}). The \textbf{dependency horizon $H$} bounds the selected continuation's dependency depth. A node with no predicted predecessor has depth 1; a dependent node has depth one greater than its deepest predicted predecessor. In the taxi example, aggregation, range merging, and comparison occupy depths 1, 2, and 3. Thus, $H=3$ can expose all three stages to the runtime within one prediction window. Depth measures tool dependencies, independently of LLM rounds. The \textbf{node budget $K$} bounds the total number of operations retained in that prediction window, across all branches and depths. Required predicted ancestors consume the same budget, and a shared ancestor counts once. Increasing $K$ retains a larger dependency graph, including more parallel branches. The \textbf{background slot count $S$} bounds concurrent speculative tool operations per task. A running operation occupies a slot until it finishes; the scheduler then reuses the slot for another ready operation.

\begin{table}
\centering
\footnotesize
\setlength{\tabcolsep}{3pt}
\renewcommand{\arraystretch}{1.0}
\begin{tabular}{@{}p{0.25\linewidth}p{0.69\linewidth}@{}}
\toprule
Control & Meaning and scope \\
\midrule
Horizon $H$ & Maximum dependency depth in one selected prediction graph. \\
Node budget $K$ & Maximum selected nodes across all branches, including required predicted ancestors. \\
Background slots $S$ & Maximum concurrent speculative tool operations per task; slots are reused as operations finish. \\
\bottomrule
\end{tabular}
\caption{Controls for graph scope and execution capacity.}
\label{tab:shadowforge-controls}
\end{table}

\subject{Binding operations.} For each candidate, the binder resolves symbolic inputs against initial task inputs, observed results, and completed predicted producers. It materializes collection inputs, normalizes arguments, and checks input types, versions, and execution eligibility. An operation becomes ready when its required inputs and applicable public conditions have been resolved. For example, a taxi range merge becomes executable after the registry contains compatible aggregates covering the required daily partitions. The binder checks the actual partition coverage and uses those aggregates to construct the merge input.Some parameters become available through intermediate observations. ShadowForge evaluates supported public selection rules using completed results and binds the corresponding parameters on predicted nodes. In MapReduce, an aggregate-based condition can determine the comparison policy. In Stacking, a completed dataset diagnostic can determine the authorized ensemble configuration. In Video, a report's provenance identifies the frame set needed for its evidence package. Public policy checks also verify that the chosen configuration is allowed for the actual dataset and profile. These checks connect the predicted operation to the task's current inputs and requirements before execution.

\subject{Advancing dependencies.} The scheduler starts ready operations while background slots are available. A completion registers the output artifact, resolves references to that producer, and triggers another pass over the selected graph. Independent operations can run concurrently, and each successor can start as soon as its own predecessors complete. In the taxi example, the Friday aggregate can enable its range merge while aggregates for other days are still running. Once both ranges for a comparison are ready, that comparison can proceed without an intervening LLM request. Predicted tool identities also guide service preparation so that startup work can overlap with the computation that supplies their inputs.

\subject{Matching and reuse.} ShadowForge assigns operations a canonical identity derived from task scope, tool and schema versions, normalized arguments, input artifact versions, and the execution environment. Aliases resolving to the same artifact share an identity, and collection normalization follows each tool's ordering semantics. This lets a formal agent request match the operation that the runtime has already prepared. If its result is ready and valid, the request returns that result. If the matching operation is running, the request joins it and waits for completion. Otherwise, the agent's requested operation executes through the normal tool path. The same identity supports deduplication as successive prediction windows encounter previously started or completed work.

\subject{Execution lifecycle.} Operation records track pending inputs, readiness, execution, completion, delivery, and termination. Failed predecessors block dependent operations from becoming ready; failed or invalid speculative results are not published. The runtime records binding decisions, execution outcomes, reuse, and publication against each operation's identity. At the agent's terminal submission, it closes the task to new speculative work and cancels remaining owned work. Artifact and execution records preserve provenance for validating returned results and accounting for task computation.

\subsection{ShadowBridge}
\label{sec:design-shadowbridge}

ShadowBridge exposes completed computation before the agent decides what to request next. It connects the result vault to the model input builder, delivering results with enough identity and provenance for the agent to use their references directly. This delivery boundary turns progress in the predicted graph into fewer intermediate agent decisions.

\subject{Waiting for the current graph.} Before the next LLM call, ShadowBridge freezes the accepted prediction graph and waits for ShadowForge to finish its executable nodes, including successors enabled by completed predecessors. Waiting ends when this work finishes or unresolved inputs prevent further progress. ShadowBridge then validates and publishes completed results together and rebuilds the model input. A watchdog handles execution faults, and task termination interrupts waiting.

\subject{Publishing usable evidence.} ShadowBridge adds completed results to the conversation before the next model request, identifying each operation, its arguments and configuration, its output and artifact references. A completed-operation index preserves these associations for reuse and submission, while a shared instruction identifies entries as actual tool outputs and directs the agent to reuse matching results. Stable serialization avoids repeated presentation scaffolding. Model-visible outputs retain decision-relevant information: MapReduce exposes summaries and references instead of large tables, while Video summarizes thresholds, counts, selections, and coverage. Full data remain in tool-accessible artifacts. The runtime reuses Inspect AI's model and tool interfaces, integrating the three components through hooks around tool execution and model dispatch. Its summary-based context manager compresses accumulated input at the configured threshold, while an evidence-retention adapter preserves tool outputs and artifact references.

\section{Evaluation}
\label{sec:evaluation}

We evaluate \sysname{} through single-task comparisons, parameter studies, and shared-load experiments with Poisson arrivals. These experiments measure task success, completion time, token consumption, reasoning rounds, and resource use.

\subsection{Experimental Setup}
\label{sec:eval-setup}

\subject{Workloads.} We use ShadowBench's 128 test tasks: 48 Stacking, 32 MapReduce, and 48 Video tasks, following the splits and grading rules in Section~\ref{sec:design-task-suite}. They cover four held-out tabular dataset sources, eight disjoint taxi weeks, and four video source and derivation components. Validation tasks support predictor evaluation and load calibration. The parameter study uses a fixed subset of 36 tasks, with three per family and 12 per scenario. Success requires satisfying all task requirements checked by the frozen graders.

\subject{Methods.} Table~\ref{tab:eval-methods} summarizes the six methods. Serial ReAct, Prewarm, PASTE-like, ShadowTool, and Batch ReAct share an Inspect-based harness, with method-specific execution and delivery policies. Serial ReAct executes one requested tool at a time without predictive runtime optimization. Prewarm adds prediction-driven service preparation. PASTE-like adapts PASTE's speculative execution approach~\cite{sui2026paste} to our graph predictor and serverless tools, executing predicted tool graphs ahead of demand while returning results only upon matching agent requests. ShadowTool is the complete runtime described in Section~\ref{sec:design}, including graph execution, binding, and proactive delivery. Batch ReAct allows the model to issue multiple tool calls in a decision. LLMCompiler uses its upstream planner, dependency scheduler, and joiner~\cite{kim2024llmcompiler}, adapted to the same task and tool interfaces. All methods receive the same public task requirements, tool contracts, and configuration catalogs, presented through their respective agent protocols.

\begin{table}
\centering
\footnotesize
\setlength{\tabcolsep}{3pt}
\renewcommand{\arraystretch}{1.0}
\begin{tabular*}{\linewidth}{@{\extracolsep{\fill}}>{\raggedright\arraybackslash}p{0.23\linewidth}>{\raggedright\arraybackslash}p{0.40\linewidth}>{\raggedright\arraybackslash}p{\dimexpr0.37\linewidth-12pt\relax}@{}}
\toprule
Method & Execution strategy & Result visibility \\
\midrule
Serial ReAct & Requested calls, serially & After each call \\
Prewarm & Prediction-driven prewarming & After each call \\
PASTE-like & Advance execution of predicted graphs & On matching requests \\
Batch ReAct & Agent-declared parallel calls & After each batch \\
LLMCompiler & Planner-generated dependency graphs & To the joiner \\
\textbf{ShadowTool} & \textbf{Advance execution of predicted graphs} & \textbf{Before the next decision} \\
\bottomrule
\end{tabular*}
\caption{Compared execution and result-delivery strategies.}
\label{tab:eval-methods}
\end{table}

We configure ShadowTool and PASTE-like with $H=3$, $K=16$, and $S=2$. Prewarm uses the same horizon and node budget. Batch ReAct and LLMCompiler determine how many tool calls to include in each response or plan, subject to the task-level call budget. To align their execution concurrency with ShadowTool and PASTE-like, which each provide one foreground call and two speculative slots, we allow at most three business tool calls to execute simultaneously; additional ready calls wait for an available slot. All six methods cover the same 128 tasks with three executions per task, for 2,304 executions. LLMCompiler retains the upstream planner and joiner behavior, including its output parsing, in our adaptation.

\subject{Platform and model.} Our two execution lanes each pair one LLM endpoint with two workers, each providing 64 logical CPUs and 62.6\,GiB RAM. The endpoints share a four-RTX-5090 host running Qwen3.6-35B-A3B-FP8 with temperature 0, seed 42, thinking disabled, and a 4,096-token output limit. Each endpoint processes one model request at a time, with prefix caching disabled. We use Inspect AI 0.3.263, triggering context compression at 24,000 tokens with a 20,000-token summary target. Serial ReAct allows at most 50 action steps and permits earlier submission. Knative services use container concurrency one and minimum scale zero; business containers receive 2\,GiB RAM and one CPU for Stacking or two CPUs for MapReduce and Video.

\subject{Single-task protocol and metrics.} Each lane runs one task at a time in the main comparison and parameter study. Every task starts from a confirmed cold state; services can remain warm for reuse within the task. Task time runs from the measured agent execution start to its terminal state, including model requests, tool waiting, and graph waiting. Post-terminal scoring and resource cleanup are measured separately. Token counts sum the provider-reported input and output usage of all model requests, including submission and context-management requests. A reasoning round is a main agent decision request; LLMCompiler's planner and joiner requests are separately reported as model API calls. We retain unsuccessful executions and intermediate errors in their measured outcomes.

We average each task's three executions, average tasks within a scenario, and weight the three scenarios equally in the main comparison. Relative reductions compare these aggregate means. All three executions use the same model seed. Parameter experiments use three repetitions on equal-sized subsets from each scenario. Source-clustered intervals use 5,000 paired bootstrap resamples, preserving each source component's tasks and repetitions. For arriving workloads, we retain the 48:32:48 task mix and use the arrival seed as the system repetition unit.

\begin{figure*}
\centering
\includegraphics[width=\textwidth]{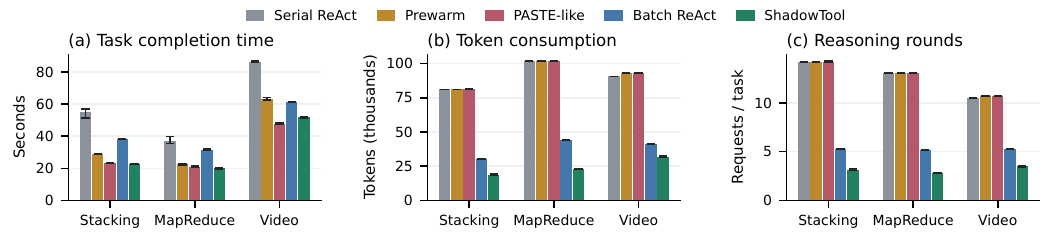}
\caption{Completion time and reasoning cost by scenario. Bars show means over tasks and repetitions; error bars span the three repetition means.}
\label{fig:eval-scenes}
\end{figure*}

\subject{Arriving-workload protocol.} We compare Batch ReAct, PASTE-like, and ShadowTool under Poisson task arrivals at rate $\lambda$. Each lane admits up to $C=4$ active tasks and $B=5$ concurrent business tool calls, including agent-requested and speculative work; these limits are selected through validation measurements (Section~\ref{sec:eval-arrivals}). Each lane also provides two service-preparation slots, with speculative execution limited to $S=2$ slots per task. Methods replay identical task orders and arrival schedules for each seed, with method order rotated. Independent 16-way scoring is excluded from latency, which runs from planned arrival to agent termination and includes admission waiting. On-time completion is the fraction of all measurement arrivals that succeed within scenario-specific, validation-derived deadlines. Throughput counts successful completions within the measurement window, including warmup tasks completing inside it; drain completions are recorded separately.

\subsection{End-to-End Effectiveness}
\label{sec:eval-effectiveness}

\subject{Overall results.} Table~\ref{tab:eval-main} reports success, mean task time, total tokens, and reasoning rounds. ShadowTool completes all 384 executions successfully, as do Serial ReAct, Prewarm, PASTE-like, and Batch ReAct. Relative to Batch ReAct, ShadowTool reduces mean completion time from 43.72 to 31.48\,s (27.99\%), total tokens from 38,457 to 24,662 (35.87\%), and reasoning rounds from 5.20 to 3.14 (39.59\%). Relative to Serial ReAct, the corresponding reductions are 47.11\%, 72.89\%, and 75.03\%. Compared with PASTE-like, ShadowTool reduces tokens by 73.16\% and reasoning rounds by 75.15\%, with mean completion time remaining largely unchanged.

\begin{table}
\centering
\footnotesize
\setlength{\tabcolsep}{3pt}
\begin{tabular}{@{}p{0.25\linewidth}rrrr@{}}
\toprule
Method & Success & Time (s) & Tokens & Rounds \\
\midrule
Serial ReAct & 384/384 & 59.53 & 90,981 & 12.58 \\
Prewarm & 384/384 & 38.32 & 91,810 & 12.64 \\
PASTE-like & 384/384 & 30.67 & 91,882 & 12.65 \\
Batch ReAct & 384/384 & 43.72 & 38,457 & 5.20 \\
LLMCompiler & 27/384 & 9.32 & 8,473 & --- \\
\textbf{ShadowTool} & \textbf{384/384} & \textbf{31.48} & \textbf{24,662} & \textbf{3.14} \\
\bottomrule
\end{tabular}
\caption{Main comparison. Means weight scenarios equally and include failed executions. LLMCompiler uses two model API calls per execution on average.}
\label{tab:eval-main}
\end{table}

\subject{Results by scenario.} Figure~\ref{fig:eval-scenes} shows consistent token savings across all three scenarios. ShadowTool reduces tokens by 64.65\%--77.23\% relative to Serial ReAct, Prewarm, and PASTE-like. Against Batch ReAct, reductions are 36.96\%, 47.51\%, and 22.70\% for Stacking, MapReduce, and Video, respectively. ShadowTool also reduces completion time beyond both serial execution and existing optimizations. Compared with Serial ReAct, task time falls by 40.05\%--58.81\% across scenarios. These gains persist against Prewarm (11.10\%--21.48\%) and Batch ReAct, with reductions of 40.87\%, 36.80\%, and 15.36\% in Stacking, MapReduce, and Video, respectively. Overall, completion time remains largely unchanged relative to PASTE-like.

\subject{LLMCompiler outcomes.} LLMCompiler fails in 357 of 384 executions (92.97\%); its 27 successes cover only nine MapReduce tasks. Among the failures, 342 encounter model-protocol errors and 15 fail task grading; 333 executions dispatch no business tool. On the 27 executions where both methods succeed, ShadowTool averages 19.42\,s and 22,000 tokens, compared with LLMCompiler's 23.35\,s and 11,111 tokens. ShadowTool is 16.83\% faster on this subset, while LLMCompiler uses fewer tokens. However, these savings accompany a low overall success rate on the evaluated workflows.

\insight{1}{ShadowTool combines reliable completion with lower latency and token cost than serial and batched execution. It reduces reasoning cost beyond request-time reuse, while the evaluated planner-based approach struggles to achieve both speed and reliability.}

\subsection{How Result Delivery Reduces Reasoning}
\label{sec:eval-delivery}

\begin{figure}
\centering
\includegraphics[width=\linewidth]{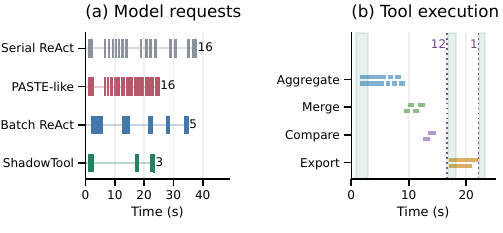}
\caption{Taxi example, first repetition: (a) model requests and task completion; (b) ShadowTool execution and result publication. Numbers indicate reasoning rounds in (a) and published results in (b). Time is relative to each agent's start.}
\label{fig:eval-delivery-timeline}
\end{figure}

\subject{From completed work to fewer decisions.} We revisit the taxi revenue task from Section~\ref{sec:background-example}. Serial ReAct uses 16 model decisions in each of its three executions: seven partition aggregations, four merges, two comparisons, two exports, and submission. PASTE-like retains the same 16 decisions and 136,545 tokens per execution, while reducing mean task time from 38.64 to 25.56\,s. Its reuse mechanism supplies results when requested, preserving the sequence of agent decisions. ShadowTool completes the task in three decisions in every repetition, averaging 28,049 tokens and 23.70\,s. The first decision initiates aggregation, and the runtime advances the predicted aggregation, merge, and comparison dependencies. Their results are available to the second decision, which requests report export. The final decision submits the completed reports. Batch ReAct takes five decisions, 46,916 tokens, and 35.74\,s. Figure~\ref{fig:eval-delivery-timeline} aligns recorded model-request intervals for the first repetition of each method and shows ShadowTool's tool execution and result publication. Twelve results are published before the second model request and one before the third, making the comparisons and remaining report available for the next decisions.

\subject{Token savings arise across requests.} Each additional decision processes the task and accumulated observations again. Using actual totals across the 384 executions, PASTE-like makes 4,836 model calls and consumes 34.82 million tokens; ShadowTool makes 1,224 calls and consumes 9.54 million. Tokens per model call increase from 7,201 to 7,798, because each ShadowTool request can contain results from more completed operations. The reduction in request count more than offsets that increase. Relative to Batch ReAct's 2,001 calls and 14.50 million tokens, ShadowTool also uses fewer requests and fewer total tokens. In the scenario-weighted main table, ShadowTool consumes 24,075 input tokens and 587 output tokens per task, compared with Batch ReAct's 36,988 and 1,469, and PASTE-like's 90,402 and 1,480. Both input and output decrease, with repeated input accounting for most of the absolute savings.

\insight{2}{Delivering completed results before the next decision lets the agent skip calls that merely request finished work. Fewer decisions more than offset the slightly larger context per request, reducing total token consumption.}

\subsection{Prediction and Delivery Analysis}
\label{sec:eval-prediction}

\subject{Offline prediction quality.} We evaluate the frozen checkpoints on 677 prefixes from 52 validation tasks using $H=3$ and $K=8$. An exact-call match requires the tool, normalized parameters, and symbolic input references, including their predicted producers, to agree with the reference continuation. Table~\ref{tab:eval-prediction} reports micro-averaged precision, recall, and F1. Precision ranges from 94.40\% to 99.90\%, and recall from 83.10\% to 88.89\%. These results quantify the selected graphs before online binding and delivery. 

\begin{table}
\centering
\footnotesize
\setlength{\tabcolsep}{4pt}
\begin{tabular}{@{}lrrrr@{}}
\toprule
Scenario & Prefixes & Precision & Recall & F1 \\
\midrule
Stacking & 342 & 94.72\% & 83.10\% & 88.53\% \\
MapReduce & 211 & 99.90\% & 88.79\% & 94.02\% \\
Video & 124 & 94.40\% & 88.89\% & 91.56\% \\
\bottomrule
\end{tabular}
\caption{Exact-call prediction quality on validation prefixes at H3/K8.}
\label{tab:eval-prediction}
\end{table}

\begin{figure}
\centering
\includegraphics[width=\linewidth]{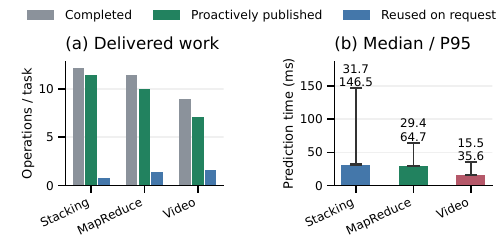}
\caption{Speculative result delivery (a) and prediction-path latency (b). In (b), bars show medians and whiskers show P95; annotations report both values.}
\label{fig:eval-runtime-overhead}
\end{figure}

\subject{Online execution and delivery.} We trace runtime operation identities across all 384 ShadowTool executions. Stacking, MapReduce, and Video produce 1,755, 1,098, and 1,291 unique completed speculative operations, respectively. Of these, 1,645, 960, and 1,024 are proactively published; 110, 138, and 235 are supplied through matching agent requests. Figure~\ref{fig:eval-runtime-overhead}(a) normalizes these counts per task. Counts deduplicate runtime keys within each execution, and publication and request-time reuse are recorded separately. Publication measures results made visible to the model; subsequent consumption requires tracing their references into later tool inputs or submission. Across the same runs, eligibility checks reject 12 speculative admissions, and tools return three MapReduce and nine Video error responses. Their recovery time and tokens remain in the task totals.

\subject{Prediction-path cost.} The Stacking, MapReduce, and Video predictors contain 173,786, 184,588, and 186,007 parameters, respectively. These executions contain 454, 267, and 503 completed prediction measurements. Figure~\ref{fig:eval-runtime-overhead}(b) shows their recorded wall times. Median prediction-path times are 31.74, 29.40, 15.51 ms, and P95 values are 146.48, 64.65, 35.57 ms, respectively. The Stacking interval includes predictor IPC and candidate calibration/schema validation; MapReduce and Video use their recorded prediction-path timers. These intervals describe prediction processing within the runtime, separately from tool execution and current-graph waiting.

\insight{3}{High prediction accuracy and millisecond-scale prediction latency enable most completed speculative results to be delivered before the agent requests them.}

\subsection{Prediction Budget and Parallelism}
\label{sec:eval-budgets}

\begin{figure}
\centering
\includegraphics[width=\linewidth]{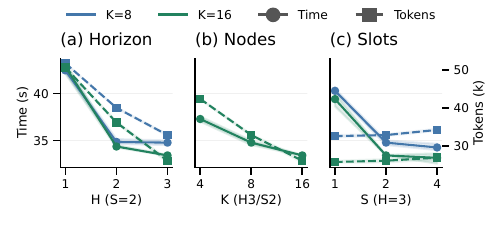}
\caption{Prediction and execution budgets. Solid curves use the shared left time axis; dashed curves use the shared right token axis. Shading spans the three repetition means.}
\label{fig:eval-budgets}
\end{figure}

We run ShadowTool on 36 tasks under 11 configurations, with three repetitions per task, producing 1,188 successful executions. The configurations vary $H\in\{1,2,3\}$ at $K\in\{8,16\}$ with $S=2$; vary $K\in\{4,8,16\}$ at H3/S2; and vary $S\in\{1,2,4\}$ at H3 with K8 and K16. Shared configurations are counted once. Figure~\ref{fig:eval-budgets} organizes these measurements by the parameter varied. Each configuration contributes 108 executions, with equal representation from the three scenarios.

\subject{Node budget.} At H3/S2, increasing K from 4 to 8 to 16 reduces mean task time from 37.28 to 34.76 to 33.40\,s, and total tokens from 42,312 to 32,810 to 26,068. The K8-to-K16 change reduces tokens by 20.55\% and reasoning rounds by 20.36\%, with a 3.92\% reduction in time. More nodes allow the selected graph to cover additional branches and their required predecessors. Stacking and MapReduce show the largest token reductions for this change, 25.20\% and 32.96\%; Video's reduction is 4.20\%. We therefore select $K=16$: among the tested node budgets, it achieves the lowest mean task time and token consumption, with the larger graph primarily benefiting reasoning efficiency.

\subject{Dependency horizon.} At K16/S2, H1, H2, and H3 take 42.83, 34.35, and 33.40\,s and consume 50,582, 36,109, and 26,068 tokens, respectively. Extending H1 to H3 reduces reasoning rounds from 6.26 to 3.30, allowing more dependent computation to complete between decisions. The H2-to-H3 token reduction is 27.81\%, although the time reduction is 2.76\%. The effect differs across workflows: at K16/S2, Stacking S2 uses three decisions on average with H2 and 4.78 with H3, with token consumption increasing from 18,032 to 34,414. We select $H=3$ because it yields the lowest aggregate time and token consumption among the tested horizons; the main benefit of extending beyond $H=2$ is fewer reasoning rounds and lower token cost.

\subject{Execution slots.} At H3/K16, increasing S from one to two reduces time from 39.40 to 33.40\,s (15.21\%), while the mean number of reasoning rounds remains 3.30. Increasing S from two to four yields a further 0.78\% time reduction, to 33.14\,s, accompanied by 3.08\% more tokens and 3.23\% more sampled Pod CPU time. The source-clustered 95\% bootstrap interval for this final time change spans a 2.62\% reduction to a 0.65\% increase. Four slots are faster on 18 of the 36 tasks after averaging repetitions. These results show diminishing returns beyond two slots: doubling concurrency to four adds little mean speedup while increasing token and CPU consumption. We therefore select $S=2$, giving the main configuration $H=3$, $K=16$, and $S=2$.

\insight{4}{Expanding prediction scope and execution parallelism yields diminishing returns, motivating a balance between reasoning savings, latency, and resource cost.}

\subsection{Performance Under Arriving Workloads}
\label{sec:eval-arrivals}

To simulate independently arriving tasks contending for shared resources in production, we evaluate ShadowTool's performance under Poisson task arrivals sharing model and tool resources. Each lane admits up to $C$ active tasks sharing a budget of $B$ concurrent business tool calls. We select $B=5$ and $C=4$ on 24 validation tasks: increasing $B$ from 3 to 5 reduces tool queueing and improves throughput for all three methods, while $C=4$ is the smallest tested admission limit reaching at least 95\% of each method's best measured throughput at $B=5$. This budget is the largest common candidate permitted by worker memory. ShadowTool, Batch ReAct, and PASTE-like use the same configuration and arrival schedules.

\subject{Calibrating arrival rates.} Using this configuration, we measure Batch ReAct's successful completions per unit time during intervals when all four task slots in a lane are occupied and further tasks are queued. The measured rate is 5.13396 tasks/minute per lane; multiplying by two gives the platform reference estimate $\mu_{\mathrm{ref}}=10.2679$ tasks/minute. An independent Poisson-arrival run at this rate completes all tasks successfully and satisfies the predefined queue-length and queue-growth criteria. We use this validated rate to normalize the offered load across methods.

We replay Poisson arrivals at $\lambda\in\{0.3,0.6,0.9,1.1\}\mu_{\mathrm{ref}}$, corresponding to 3.08, 6.16, 9.24, and 11.29 tasks/minute across the platform. We term these low, medium, critical, and pressure loads, respectively. Three methods, four rates, and three arrival seeds produce 36 complete windows. Low and medium windows each contain 128 measurement arrivals; critical and pressure windows each contain 256. In total, the experiment contains 6,912 measurement arrivals and 1,194 warmup arrivals. All measurement tasks eventually succeed, with some completing during the drain period. We report latency and deadline completion for the measurement cohort, retaining the complete arrival-to-terminal interval.

\subject{Latency and deadline completion.} ShadowTool has the lowest mean end-to-end latency at all four rates: 38.53, 39.11, 51.29, and 96.35\,s. Relative to Batch ReAct, these are reductions of 11.83\%, 16.04\%, 17.35\%, and 28.80\%. Relative to PASTE-like, the reductions are 2.25\%, 11.11\%, 27.54\%, and 56.88\%. The gap grows under critical and pressure loads, where admission waiting becomes a substantial part of completion time.

\begin{figure}
\centering
\includegraphics[width=\linewidth]{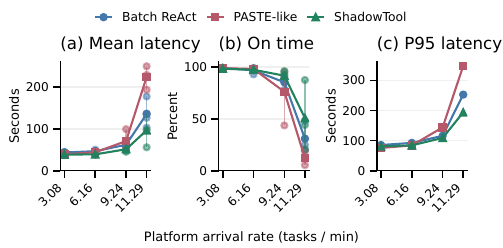}
\caption{Performance under Poisson arrivals. In (a,b), lines show three-seed means, points show individual seeds, and whiskers show their range. Panel (c) reports pooled P95 latency.}
\label{fig:eval-arrival-latency}
\end{figure}

For on-time completion, all methods use the same validation-derived deadlines: 95.70\,s for Stacking, 79.04\,s for MapReduce, and 100.77\,s for Video. At critical load, 91.67\% of ShadowTool arrivals succeed within their deadlines, compared with 85.29\% for Batch ReAct and 76.17\% for PASTE-like. At pressure load, the rates are 50.78\%, 30.99\%, and 12.11\%, respectively. Tail behavior also changes with load. ShadowTool's pooled P95 is 6.63\% above PASTE-like at low load and 0.32\% above it at medium load; at critical and pressure loads, it is 24.27\% and 44.30\% lower. At pressure load the absolute P95 values are 193.75\,s for ShadowTool, 252.84\,s for Batch ReAct, and 347.85\,s for PASTE-like. Figure~\ref{fig:eval-arrival-latency} presents mean latency, deadline completion, and pooled P95 in separate panels. All three methods retain a backlog at the end of the pressure windows; their eventual success includes draining that backlog.

\subject{Where the time is saved.} At pressure load, Batch ReAct spends 89.11\,s waiting for admission and 46.21\,s active, for a total of 135.32\,s per task. ShadowTool spends 54.13\,s waiting and 42.22\,s active, totaling 96.35\,s. Of the 38.97\,s mean latency difference, 34.98\,s is the difference in admission waiting. PASTE-like spends 173.63\,s waiting and 49.83\,s active. The model endpoints are occupied for 29.45\% of the measurement window under ShadowTool, compared with 60.11\% under Batch ReAct and 75.19\% under PASTE-like. ShadowTool makes 3.17 model requests per task, compared with 5.21 and 12.60. These measurements connect reduced model interaction with lower endpoint occupancy and lower admission waiting in the shared system.

\begin{figure}
\centering
\includegraphics[width=\linewidth]{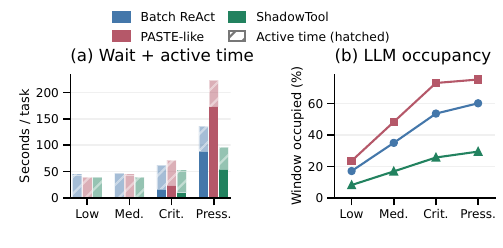}
\caption{Admission waiting (solid) and active time (hatched), alongside model endpoint occupancy. Values average three arrival seeds.}
\label{fig:eval-queue-decomposition}
\end{figure}

Figure~\ref{fig:eval-queue-decomposition} separates the non-overlapping admission and active intervals and shows model occupancy alongside them.

\begin{figure}
\centering
\includegraphics[width=0.75\linewidth]{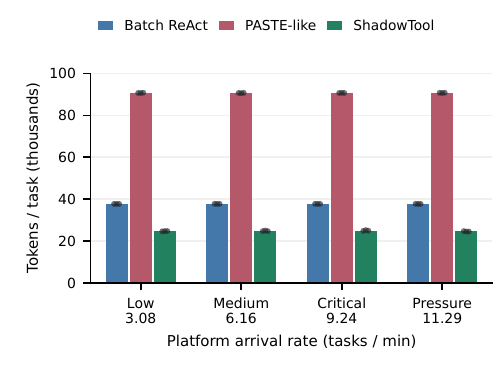}
\caption{Token consumption per measurement task under Poisson arrivals. Bars show three-seed means; dots show individual seed means.}
\label{fig:eval-arrival-tokens}
\end{figure}

\subject{Token consumption under load.} ShadowTool maintains its token savings across all four arrival rates (Figure~\ref{fig:eval-arrival-tokens}), consuming 72.43\%--72.89\% fewer tokens than PASTE-like and 33.76\%--34.83\% fewer than Batch ReAct. It averages 3.17--3.21 model requests per task, compared with approximately 5.21 for Batch ReAct and 12.60 for PASTE-like. Fewer requests continue to offset the slightly larger context per decision as load increases. Token accounting includes all model requests for measurement tasks through completion, including those finishing during draining.

\insight{5}{Under concurrent task arrivals, fewer model decisions reduce model occupancy and admission waiting, widening ShadowTool's latency advantage as load increases while preserving token savings.}

\subsection{Resource Use}
\label{sec:eval-resources}

\subject{Single-task tool cost.} With equal weights across scenarios, ShadowTool consumes 29.15 sampled Pod CPU-seconds per task, compared with 30.17 for Batch ReAct, 29.86 for PASTE-like, and 25.34 for Prewarm. The corresponding CPU-request residency integrals are 307.91, 304.60, 315.51, and 346.56 core-seconds. Residency integrates declared CPU requests over Pod lifetimes, whereas sampled CPU measures observed execution, including speculative and canceled work, service execution, and sidecars. ShadowTool's tool CPU consumption is comparable to Batch ReAct and PASTE-like, and 15.01\% higher than Prewarm.

\begin{figure}
\centering
\includegraphics[width=\linewidth]{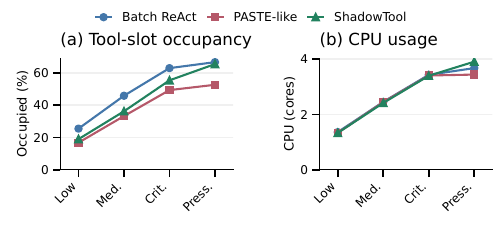}
\caption{Tool resource use under Poisson arrivals, averaged over three matched windows. CPU usage is sampled CPU-seconds divided by window duration.}
\label{fig:eval-resources}
\end{figure}

\subject{Resource use under concurrent arrivals.} At pressure load (Figure~\ref{fig:eval-resources}), ShadowTool occupies 65.38\% of the shared business invocation budget, compared with 66.59\% for Batch ReAct and 52.57\% for PASTE-like. Average sampled CPU usage is 3.91 cores, versus 3.68 and 3.44, respectively---increases of 6.33\% and 13.55\%. We divide each run's sampled CPU-seconds by its measurement duration, then average the three runs. CPU accounting counts each unique Pod once, even when serving multiple tasks; warmup and drain remain separate.

\insight{6}{ShadowTool delivers substantial latency and token savings with little additional tool CPU cost: comparable consumption on individual tasks and only a modest increase under concurrent arrivals.}

\section{Related Work}
\label{sec:related-work}

\subject{Agent Workflow Optimization.} Agent methods and frameworks organize reasoning, tool use, and multi-agent interactions~\cite{yao2023react,wu2023autogen}. Optimization systems tune prompts and component configurations~\cite{khattab2024dspy,wu2025optimas}, generate and refine workflows~\cite{zhang2025aflow,li2024autoflow,niu2025flow}, and select execution plans for AI-powered analytics~\cite{liu2025palimpzest}. ReWOO separates planning from tool observations to reduce repeated prompting~\cite{xu2023rewoo}, while LLMCompiler expresses tool dependencies to enable parallel execution~\cite{kim2024llmcompiler}. These approaches optimize agent programs and tool requests; ShadowTool advances predicted computation and proactively delivers results while preserving decisions informed by intermediate observations.

\subject{Runtime and Serverless Optimization.} Runtime systems exploit application context for LLM request scheduling~\cite{lin2024parrot,luo2025autellix} and finer-grained dataflow for parallelism and pipelining~\cite{tan2025teola,raghavan2025alto}. Pie exposes programmable inference control~\cite{gim2025pie}, while HedraRAG coordinates generation and retrieval through graph transformations~\cite{hu2025hedrarag}. Sarathi-Serve improves inference scheduling through chunked prefill~\cite{agrawal2024sarathi}, and ServerlessLLM reduces model-loading and migration costs~\cite{fu2024serverlessllm}. CacheBlend fuses cached retrieval contexts~\cite{yao2025cacheblend}; CacheGen compresses and streams KV state~\cite{liu2024cachegen}; Preble jointly manages distributed prefix reuse and load balancing~\cite{srivatsa2025preble}. Dirigent and KUBEDIRECT reduce serverless orchestration overhead~\cite{cvetkovic2024dirigent,qi2026kubedirect}. Serverless systems optimize cold starts through workload-aware provisioning and prewarming~\cite{shahrad2020serverless,daw2020xanadu}, coordinate resource allocation across workflow stages~\cite{mahgoub2022orion,zhou2023aquatope}, and reduce communication through locality, data passing, and function placement~\cite{sreekanti2020cloudburst,mahgoub2021sonic,kotni2021faastlane}. DAG transformations and resource-aware merging further reduce workflow overhead~\cite{mahgoub2022wisefuse,zhang2025quilt}. SpecFaaS overlaps dependent functions using control prediction and memoized inputs, validating speculation before committing outputs~\cite{stojkovic2023specfaas}. For agentic workloads, Murakkab separates declarative workflows from execution configurations to jointly optimize model selection, hardware mapping, and orchestration~\cite{chaudhry2026murakkab}; FAME provides QoS-aware asynchronous service orchestration~\cite{kollorath2026fame}. PASTE predicts concrete future tool calls, overlaps them with model generation, and jointly schedules tool work and returning LLM sessions; speculative results become visible when the model confirms matching calls~\cite{sui2026paste}. ShadowTool proactively delivers results from an executed continuation graph before the next model request, eliminating intermediate requests for completed work and their repeated context processing.

\section{Conclusion}
\label{sec:conclusion}

ShadowTool connects serverless execution with agent reasoning through proactive result delivery. By predicting tool graphs, binding inputs at runtime, and delivering completed results before the next decision, it advances computation with fewer model interactions. Across ShadowBench's three scenarios, single-task comparisons, parameter ablations, and Poisson-arrival experiments demonstrate substantial interaction and token savings, improved execution efficiency, and lower latency under shared load at modest tool resource cost. Future work includes using execution feedback to adapt graph prediction, prediction budgets, and delivery policies to evolving workflows and changing load.

\bibliographystyle{plain}
\bibliography{references}
\end{document}